\pdfoutput=1
\documentclass[11pt,a4paper]{article}
\usepackage[T1]{fontenc}
\usepackage[utf8]{inputenc}
\usepackage{lmodern}
\usepackage[margin=22mm,headheight=14pt]{geometry}
\usepackage{amsmath,amssymb}
\usepackage{graphicx}
\usepackage{booktabs}
\usepackage{pifont}
\usepackage{xcolor}
\usepackage{microtype}
\usepackage[super,sort&compress]{natbib}
\setcitestyle{super,comma}

\usepackage{caption}
\usepackage{newfloat}
\DeclareFloatingEnvironment[
  fileext=loef,
  listname={List of Extended Data Figures},
  name={Extended Data Fig.},
  placement=tbp
]{extfigure}
\usepackage{url}
\usepackage{hyperref}
\hypersetup{colorlinks=true,linkcolor=black,citecolor=black,urlcolor=blue,
  pdftitle={Universal crystal structure determination from powder diffraction via deep learning and a closed-loop agentic framework},
  pdfsubject={PRISM research manuscript}}
\newcommand{\captionFigOne}{%
\textbf{PRISM unifies universal crystal-structure determination via symmetry-manifold flow matching and verifiable physical search.}
\textbf{A}, Powder X-ray diffraction (PXRD) projects a 3D reciprocal lattice onto a 1D profile, causing phase loss, peak overlap and experimental artefacts.
\textbf{B}, PRISM couples a discrete symmetry predictor (\texttt{P-PXRD}) and a forward-diffraction-guided symmetry-manifold flow-matching generator (\texttt{G-PXRD}) inside a closed-loop diagnostic agent that resamples, revises hypotheses or refines candidates before outputting ranked structures with a confidence report.
\textbf{C}, Unified training corpus ($N=1,151,473$ deduplicated structures) spanning seven chemical classes, seven crystal systems and all 230 space groups.
\textbf{D}, Accuracy--time frontiers on 206 unseen experimental COD patterns (packing RMSD $<2$~\AA; 30--1,800~s per-target wall-clock budgets) comparing blind \texttt{PRISM Unknown SG} (peak Top-1 44.7\%, oracle 69.4\%) and \texttt{PRISM Known SG} (50.5\%, oracle 74.3\%) against \texttt{GALLOP-Pawley} (peak 13.1\% at 120~s; open diamonds, non-frontier checkpoints) and \texttt{FOX-PT} (6.3\% at 1,800~s).
Curves trace non-dominated checkpoints per method; error bars show 95\% DOI-cluster bootstrap CIs (128 clusters, 2,000 resamples).
}

\newcommand{\captionFigTwo}{%
\textbf{Independent evaluation of symmetry deciphering (\texttt{P-PXRD}) and diffraction-conditioned manifold generation (\texttt{G-PXRD}).}
\textbf{A}, Space-group Top-1, Top-5 and 1-hop neighbourhood accuracy alongside conditional $Z\mid\mathrm{SG}$, Wyckoff point-group ($\mathrm{PG}\mid\mathrm{SG}$) and degree-of-freedom ($\mathrm{DOF}\mid\mathrm{SG}$) accuracies on the held-out test split ($N=11,574$; $Z$ on $n=9,402$), comparing \texttt{P-PXRD} with chemistry-only \texttt{P-noPXRD}.
\textbf{B}, Space-group Top-1 (64.4\%), Top-5 (93.6\%) and 1-hop recall (98.7\%) across all 230 space-group frequency bins (left), probability calibration ($\mathrm{ECE}=1.61\%$; middle) and error propagation when conditioning $Z$, PG and DOF heads on predicted Top-1 versus true space groups ($Z$ drops $-26.7$~pp; right).
\textbf{C}, True-symmetry accuracy ($K=1,024$, 1,000-crystal benchmark; $<2$~\AA\ RMSD) for \texttt{G-PXRD} (69.3\% Top-1, 91.5\% oracle) versus \texttt{G-noPXRD} (36.0\% strict, 43.3\% reranked) across four chemical classes (left) and seven crystal systems (right).
\textbf{D}, Budget scaling ($K=16$ to $1,024$) of Top-1/oracle solve rates (top) and median Top-1/oracle RMSD and linear $R_{\mathrm{wp}}$ (bottom).
\textbf{E}, Stereochemical and lattice fidelity: bond validity (99.9\%) and clash-free rate (100.0\%; left), relative volume error (median 0.49\% vs 7.19\%, 15$\times$ reduction; middle) and aligned lattice Frobenius error (0.46\% vs 10.84\%, 24$\times$ reduction; right).
Error bars and bands show 95\% bootstrap CIs (2,000 resamples).
}

\newcommand{\captionFigThree}{%
\textbf{End-to-end PRISM resolution, complexity scaling, external symmetry leverage and applicability boundaries on the 1,000-crystal benchmark.}
\textbf{A}, Blind unknown-SG Top-1 (44.2\% to 52.8\%) and pool oracle (55.9\% to 76.1\%) solve rates ($<2$~\AA\ RMSD) across $K=16$ to $1,024$.
\textbf{B}, Median Top-1 (1.91 to 1.66~\AA) and oracle (1.78 to 1.12~\AA) packing RMSD across $K=16$ to $1,024$.
\textbf{C}, Blind Top-1 ($\pm 95\%$ CI) and oracle accuracy ($K=1,024$) stratified by reference symmetry-operation count $|G|$ (including identity and centring; left), heavy-atom count $N_{\mathrm{atoms}}$ (middle) and rotatable bonds $N_{\mathrm{rot}}$ (right).
\textbf{D}, Information and symmetry ladder at $K=1,024$, from blind chemistry-only generation (22.4\%) through \texttt{P-noPXRD + G-PXRD} (42.3\%), blind \texttt{PRISM Unknown-SG} (52.8\%), \texttt{Known-SG} (56.6\%), \texttt{Fixed-Lat.} (66.5\%) and unconstrained \texttt{G-PXRD True-Sym.} (69.3\%, 91.5\% oracle).
\textbf{E}, Applicability map over structural DOF and low-$Q$ peaks (left), confidence reliability ($\mathrm{ECE}=14.8\%$; top right) and selective risk--coverage curves comparing cross-SG margin confidence (94.0\% precision at 10\% coverage) with linear $R_{\mathrm{wp}}$ (bottom right).
\textbf{F}, Five-way outcome attribution across all 1,000 targets and four classes: Rank-1 direct solves (34.8\%), closed-loop rescues (18.0\%), ranker misses (23.3\%), generator misses (18.6\%) and uncovered space groups (5.3\%).
}

\newcommand{\captionFigFour}{%
\textbf{Diffraction information content, physical causality, degradation resilience and controller telemetry.}
\textbf{A}, Progressive degradation curves from clean (\texttt{d0}) to severe distortion (\texttt{d5}) plus single-tail (\texttt{S-t}), joint-tail (\texttt{J-t}) and blind (\texttt{Bl.}) regimes on the 1,000-crystal benchmark for \texttt{P-PXRD} (\texttt{P-noPXRD} floor 23.1\%; left), \texttt{G-PXRD} (middle) and PRISM (right).
\textbf{B}, Counterfactual interventions comparing matched scans against unconditioned reranked (\texttt{NoPX+RR}), strict unconditioned (\texttt{Strict No}), zeroed blank (\texttt{Zero PX}) and randomly mismatched (\texttt{Mismatch}) scans; mismatched scans drop PRISM $-41.2$~pp to 11.6\%.
\textbf{C}, Polymorph cross-switching across 16 compositionally identical pairs (32 directed swaps) for SG prediction (left) and 3D reconstruction (34.4\% Top-1, 46.9\% oracle; middle), with bidirectional switching on hybrid perovskite \texttt{hoip\_kim2017:0048/0049} (right).
\textbf{D}, Single-factor sweeps on 500 crystals ($K=256$) across noise, broadening, peak shift and texture (left), $Q_{\max}$ truncation from 4.6 to 1.5~\AA$^{-1}$ (middle; \texttt{P-PXRD SG}, SG Top-1; \texttt{G-PXRD}/PRISM, $<2$~\AA\ solve rate) and peak-shift $\times$ texture interaction (right).
\textbf{E}, Controller telemetry from \texttt{d0} to zero-input \texttt{Z0}: hypothesis pruning and surviving hypotheses (left) alongside Pawley anchoring and Stage~3 rescue trigger rates (right).
}

\newcommand{\captionFigFive}{%
\textbf{Value added by the verifiable closed loop against open-loop baselines.}
\textbf{A}, Iso-budget scaling ($K=32$ to $1,024$; 1,000 crystals) comparing \texttt{PRISM Adaptive} (52.8\%, 65~s), \texttt{PRISM Early-Stop} (53.7\%, 53~s), \texttt{Fixed-Schedule} (53.5\%, 223~s; 3.4$\times$ / 4.2$\times$ slower), \texttt{One-shot + Post-Ref} (51.4\%, 58~s) and \texttt{One-shot} (49.9\%; $+2.9$~pp, McNemar $p=0.013$).
\textbf{B}, Paired leave-one-out ablations for Stage~4 Rietveld refinement ($-1.3$~pp), Stage~3 algebraic rescue ($-0.9$~pp), multi-scale ranker V4 ($-0.5$~pp) and periodic quotient connectivity ($-32.1$~pp overall; $-64.2$~pp across 500 periodic crystals).
\textbf{C}, Gains stratified by initial SG rank (left; largest gain on \texttt{Rank 2--8}, $+5.4$~pp over \texttt{One-shot}, $p=0.029$), Stage~0--4 Top-1/median RMSD progression (middle) and paired $\Delta\mathrm{RMSD}$ distribution (68.4\% improved, median $-0.11$~\AA, mean $-0.36$~\AA; right).
\textbf{D}, Closed-loop rescue traces for 1D coordination polymer \texttt{cod:7041590} (Rank-3 SG~15 refined from 5.89 to 1.64~\AA, vs 2.64~\AA\ one-shot; left) and metal complex \texttt{csd:2027023} (Rank-6 SG~11 promoted from initial SG~15 to 0.34~\AA\ via low-$Q$ peak matching, vs 0.91~\AA\ without mutation; right).
}

\newcommand{\captionFigSix}{%
\textbf{Zero-leakage validation on 206 unseen experimental COD powder diffraction patterns.}
\textbf{A}, Top-1 and oracle solve rates ($<2$~\AA\ RMSD, 1,800~s budget; left) and median valid packing RMSD (right) for \texttt{FOX-PT} (6.3\% Top-1, 18.9\% oracle), \texttt{GALLOP-Pawley} (11.7\%, 30.1\%), unconditioned \texttt{No-PXRD} (25.2\%, 60.7\%) and \texttt{+Rerank} (29.1\%), single-pass \texttt{One-shot} (39.8\%, 68.9\%) and \texttt{+Post-Ref} (41.7\%), blind \texttt{PRISM Unk.} (44.7\%, 69.4\%; median RMSD 1.70~\AA) and \texttt{PRISM Known} (48.5\% endpoint, 74.3\% oracle; 95\% DOI-cluster bootstrap CIs).
\textbf{B}, Blind Top-1 ($\pm 95\%$ DOI-cluster CI) and oracle accuracy stratified by radiation source (87 synchrotron, 119 laboratory), measured $Q_{\max}$, signal-to-background ratio (SBR; 124 total-count scans), chemical class (120 0D organic, 28 inorganic, 20 1D polymer, 38 2D/3D framework) and heavy-atom count ($N_{\mathrm{atoms}}$).
\textbf{C}, Representative blind reconstructions across all four families comparing observed and calculated profiles in $Q$, difference curves, Bragg ticks and predicted 3D structures: \texttt{COD 7123330} (2D/3D framework, 0.824~\AA, SG~194, 0.28~\AA, $R_{\mathrm{wp}}=0.32$), \texttt{COD 1546047} (0D organic coumarin, 1.541~\AA, SG~19, 1.65~\AA, $R_{\mathrm{wp}}=0.25$), \texttt{COD 1518798} (1D polymer, 0.700~\AA, SG~88, 0.22~\AA, $R_{\mathrm{wp}}=0.49$) and \texttt{COD 2240592} (inorganic $\mathrm{Ba(ClO_4)_2}$, 1.541~\AA, SG~70, 0.28~\AA, $R_{\mathrm{wp}}=0.63$).
\textbf{D}, Seven-way failure taxonomy across all 114 unsolved patterns, led by in-pool ranker misses (44.7\%, 51), high complexity (20.2\%, 23) and texture/multiphase artefacts (14.9\%, 17).
\textbf{E}, Selective prediction curves showing cross-space-group margin confidence reaches 100.0\% Top-1 accuracy at 10\% coverage (21/21, 2.2$\times$ enrichment; median RMSD 0.47~\AA) and 95.1\% at 20\%, outperforming raw linear $R_{\mathrm{wp}}$ (76.2\% at 10\%).
}

\newcommand{\captionExtendedDataOne}{%
\textbf{Neural architecture and hierarchical symmetry inference of \texttt{P-PXRD}.}
\texttt{P-PXRD} (57.54M parameters) fuses a 4-layer molecular-graph encoder (with 16D automorphism invariants) and a 4-layer multiscale PXRD encoder (with radial Patterson and Wilson intensity statistics) via a 6-layer Pre-LN Transformer and gated bidirectional cross-attention.
Four macroscopic symmetry heads---crystal system (7), Laue class (11), Bravais lattice (14) and centrosymmetry (2)---fuse hierarchically to rank all 230 space groups ($\mathrm{SG}_1,\ldots,\mathrm{SG}_K$).
Conditioned on each space group and predicted cell volume ($V_{\mathrm{cell}}$), a volume-closure head infers $P(Z\mid\mathrm{SG})$, followed by International-Tables-constrained Wyckoff enumeration that retains admissible assignments (green tick) and prunes invalid ones (red cross).
}

\newcommand{\captionExtendedDataTwo}{%
\textbf{Architecture, per-step diffraction feedback and crystal-graph construction of \texttt{G-PXRD}.}
\textbf{A}, \texttt{G-PXRD} (433.50M parameters) evolves asymmetric-unit Wyckoff coordinates $w(t)$ and crystal-system-masked lattice variables $q(t)$ over 20 rectified-flow steps ($t = 1 \to 0$).
At each step, exact symmetry expansion reconstructs the central cell and $3\times3\times3$ neighbourhood for periodic message passing, while forward diffraction renders the calculated profile and Bragg comb alongside the observed scan; a multiscale PXRD encoder supplies keys and values ($K, V$) to six macro-blocks ($\times 6$; two Orbit-DiT blocks plus orbit-level cross-attention each, 12 DiT layers total).
Full-cell velocities $v$ project back onto the Wyckoff tangent space $T_x\mathcal M$ ($v_\parallel$) and lattice mask via Reynolds averaging before second-order ODE updates.
\textbf{B}, Symmetry expansion, $3\times3\times3$ supercell extension and dual graph construction illustrated on the nicotinamide--anthranilic acid 0D co-crystal (plotted counts, distances and percentages correspond to this example).
Expanding the asymmetric unit into the central cell and its $3\times3\times3$ periodic supercell (left, showing in-cell and cross-cell neighbours around \texttt{B1:O9}) yields two complementary graphs: a covalent connectivity graph ($\mathcal G_{\mathrm{cov}}$; middle) encoding 1--2 bonds, 1--3 bond angles and 1--4 torsions without intermolecular edges, and a supercell non-covalent contact graph ($\mathcal G_{\mathrm{pbc}}$; right, $k = 12$ neighbours per atom) capturing in-cell and cross-cell packing contacts coloured by distance $d$.
}
\title{\vspace{-1.2cm}\bfseries Universal crystal structure determination from powder diffraction via deep learning and a closed-loop agentic framework}
\author{%
Wendi Cai\textsuperscript{1,\dag} and Fanyang Mo\textsuperscript{1,2,3,4,*}\\[0.5em]
\begin{minipage}{0.96\textwidth}
\raggedright\small
\textsuperscript{1}School of AI for Science, Peking University Shenzhen Graduate School, Shenzhen 518055, China\\
\textsuperscript{2}School of Advanced Materials, Peking University Shenzhen Graduate School, Shenzhen 518055, China\\
\textsuperscript{3}Guangdong Provincial Key Laboratory of Nano-Micro Materials Research, Peking University Shenzhen Graduate School, Shenzhen 518055, China\\
\textsuperscript{4}State Key Laboratory of Advanced Waterproof Materials, School of Materials Science and Engineering, Peking University, Beijing 100871, China\\[\baselineskip]
\textsuperscript{\dag}Work completed during an internship at ByteDance.\\
\textsuperscript{*}Corresponding author: Fanyang Mo (\href{mailto:fmo@pku.edu.cn}{fmo@pku.edu.cn})
\end{minipage}}
\date{}

\begin{document}
\maketitle
\thispagestyle{plain}

\begin{abstract}
Determining three-dimensional crystal structures from powder X-ray diffraction (PXRD) is a longstanding inverse problem in chemistry and materials science, because one-dimensional projection erases reflection phases and overlaps diffraction peaks.
Existing machine-learning solvers remain chemically fragmented---largely limited to inorganic lattices or rigid frameworks---and rely on open-loop prediction that leaves forward diffraction physics untapped.
Here we introduce PRISM, a universal powder-inversion framework spanning flexible organic molecules, inorganic solids and extended periodic networks across all seven crystal systems and 230 space groups.
PRISM integrates two deep-learning models---a multimodal crystallographic symmetry predictor and a symmetry-manifold flow-matching crystal generator guided by real-time forward diffraction---within a closed-loop agent that interprets diffraction residuals to revise symmetry hypotheses, resample conformations and refine structures.
On a 1,000-crystal benchmark, blind PRISM resolves 53.7\% of targets within 2~\AA\ packing RMSD in 53~s, rescues misranked symmetries beyond open-loop generation, responds causally to diffraction cues across pattern distortions and polymorphs, and reaches 69.3\% without retraining when external symmetry is supplied.
On 206 unseen experimental patterns from the Crystallography Open Database, blind PRISM solves 44.7\% of structures---3.8-fold higher than GALLOP-Pawley and 7.1-fold higher than FOX parallel tempering---reaches up to 50.5\% with known space groups and identifies reliable solutions with 100.0\% precision at 10\% coverage (95.1\% at 20\%).
By replacing black-box prediction with verifiable, symmetry-aware physical reasoning, PRISM provides a rapid, self-auditing platform for pharmaceutical solid-form screening, functional-material discovery and expert-guided crystallography.
\end{abstract}

\section*{Introduction}

Determining the three-dimensional atomic arrangement of crystalline solids is foundational to chemistry, materials science and pharmaceutical development, because crystal packing governs the physical, chemical and functional properties of solid matter~\citep{cruzcabeza2015importance}.
In practice, however, most newly synthesized compounds, reaction intermediates and functional materials form only microcrystalline powders unsuitable for single-crystal X-ray diffraction.
Powder X-ray diffraction (PXRD) is routinely accessible for such polycrystalline samples, yet recovering a three-dimensional crystal structure directly from a one-dimensional powder pattern remains one of crystallography's most persistent inverse problems (Fig.~\ref{fig:fig1}A)~\citep{harris2001}.
Compressing three-dimensional diffraction information onto a single angular axis erases reflection phases and causes distinct peaks to overlap heavily, an ambiguity further compounded in real experiments by background scattering, peak broadening and preferred crystallite orientation~\citep{rietveld1969,pawley1981,dollase1986}.

Classical \textit{ab initio} powder structure determination breaks this inverse problem into a sequential workflow: indexing the unit cell~\citep{boultif2004dicvol}, assigning the space group~\citep{aroyo2016itc}, searching atomic arrangements in direct space---such as by simulated annealing, parallel tempering or Pawley-guided local optimization~\citep{favrenicolin2002fox,spillman2021gallop}---and completing the model with Rietveld refinement~\citep{rietveld1969,pawley1981,harris2001}.
Although physically transparent, this pipeline is fragile whenever peak overlap prevents reliable indexing and degrades rapidly as molecular flexibility, independent component count or unit-cell volume increases.
Purely computational crystal structure prediction bypasses experimental indexing altogether, yet exploring high-dimensional conformational and packing landscapes with quantum-mechanical energy ranking remains too costly for routine structural elucidation~\citep{price2014predicting,hoja2019reliable,firaha2023realworld}.

Deep generative models have recently opened a data-driven route to crystal structure prediction and powder inversion, yet existing methods remain sharply fragmented in chemical scope.
On one front, unconditional generative models can now synthesize plausible inorganic lattices~\citep{diffcsp,jiao2024diffcsppp,flowmm,levy2025symmcd,ekstrom2025wyckoffdiff,zeni2025mattergen} and flexible organic molecular crystals~\citep{oxtal,cai2026sala} \textit{de novo}, but because they sample without experimental diffraction conditioning, they cannot directly solve an observed powder pattern.
On the inverse-problem front, diffraction-conditioned neural solvers---complemented by learned symmetry classifiers~\citep{cao2024simxrd}---have achieved rapid progress on compact inorganic lattices~\citep{riesel2024crystalyze,guo2025pxrdnet,li2025pxrdgen,johansen2025decifer}.
A separate line of work extends powder inversion to porous metal--organic frameworks~\citep{yaghi2003reticular}, but relies on assembling rigid building blocks or coarse-grained node--linker templates rather than modelling flexible intramolecular conformations~\citep{lai2025xtalnet,feng2026xrd2mof}.
Consequently, no existing diffraction-conditioned solver unifies flexible molecular solids, inorganic crystals and extended periodic networks within a single general-purpose framework.

Beyond restricted chemical scope, current neural PXRD solvers suffer from a second fundamental limitation: they operate predominantly as open-loop black boxes.
Most deep-learning models sample candidate structures in a single open-loop pass, neither tracking physical agreement along the generative trajectory nor correcting erroneous symmetry assignments once predictions fail to match the observed scan.
Recent large-language-model agents for powder analysis have begun to explore iterative verification~\citep{chen2026verifiablepxrd}, but they target inorganic phases via agentic tool-use loops rather than coupling a general crystal generator directly to diffraction physics.
Crucially, powder diffraction possesses a decisive physical advantage that black-box prediction leaves untapped: any candidate three-dimensional crystal structure can be mapped deterministically and rapidly to its theoretical PXRD pattern through an exact physical forward model~\citep{rietveld1969,pawley1981}.
Comparing a forward-calculated profile against the experimental scan separates structural errors into direct, interpretable handles---peak-position and extinction discrepancies diagnose faulty unit cells or space-group symmetries, whereas relative intensity mismatches reflect atomic coordinates and molecular conformations.
Exposing these verifiable physical residuals both inside continuous structure generation and to an outer diagnostic agent therefore provides a principled route to replace open-loop guessing with transparent, closed-loop structural reasoning.

Here we introduce PRISM (Powder-diffraction Resolution via Integrated Symmetry-Manifold flow matching), a universal deep-learning and closed-loop agentic framework that determines crystal structures across flexible molecular solids, inorganic lattices and extended periodic networks spanning all seven crystal systems and 230 space groups (Fig.~\ref{fig:fig1}B,C).
PRISM unites two deep-learning modules---a multimodal crystallographic symmetry predictor (\texttt{P-PXRD}) and a symmetry-manifold flow-matching structure generator (\texttt{G-PXRD}) guided by real-time forward diffraction feedback---inside a closed-loop diagnostic agent (Fig.~\ref{fig:fig1}B).
These two neural modules are trained on 1,151,473 deduplicated crystals curated from 17 experimental and computational repositories (Fig.~\ref{fig:fig1}C), while all candidate scoring, gating and refinement rely solely on forward diffraction physics and stereochemical geometry without interatomic potentials.
During search, the agent monitors diffraction-profile agreement, peak-position consistency and stereochemical plausibility across active candidates, using these physical observations to refine unit-cell parameters, resample molecular conformations, revise discrete space-group hypotheses or perform final structure refinement.
Through this closed-loop cycle, the agent rescues misranked symmetry hypotheses, progressively sharpens atomic accuracy and outputs ranked candidate structures together with a quantitative confidence score that automatically flags reliable solutions.
Furthermore, because PRISM explicitly decouples discrete symmetry inference from continuous atomic generation, experimentalists can inject partial or complete symmetry constraints obtained from complementary probes---such as three-dimensional electron diffraction (3D ED)~\citep{gruene2021ed}, synchrotron indexing, solid-state nuclear magnetic resonance (NMR)~\citep{paruzzo2018chemical} or second-harmonic generation---directly at inference time, collapsing the structural search space without model retraining.

To evaluate this framework systematically, we first detail the unified architecture of PRISM's deep-learning modules and closed-loop agent, and then test the symmetry predictor and manifold generator independently to quantify how diffraction cues govern discrete symmetry inference and continuous atomic assembly.
We next assess end-to-end resolution across a chemically diverse crystal benchmark, mapping structural-complexity scaling, the retraining-free leverage of external symmetry constraints, operational applicability limits and failure attribution.
To establish that PRISM genuinely reasons from diffraction physics rather than memorizing chemical priors, we probe its causal response under progressive pattern degradation, counterfactual spectrum interventions and polymorph cross-switching, before isolating the incremental value of the closed-loop agent over open-loop baselines and illustrating how crystallographers can inspect and steer its search.
Finally, we benchmark PRISM against modern direct-space solvers on unseen real experimental patterns from the Crystallography Open Database (COD)~\citep{grazulis2012cod} (overviewed in Fig.~\ref{fig:fig1}D and analysed in detail in Fig.~\ref{fig:fig6}), examining real-world generalization, experimental failure modes and self-auditing confidence triage.
By transforming powder structure determination from a fragmented, fragile workflow into a unified, physically verifiable framework, PRISM creates new opportunities for pharmaceutical solid-form screening, functional-material discovery, time-resolved \textit{in situ} crystallography and autonomous experimentation.
\section*{Results}

\subsection*{Symmetry-manifold deep learning and closed-loop search unify powder inversion}

\begin{figure}[!tbp]
\centering
\includegraphics[width=\linewidth]{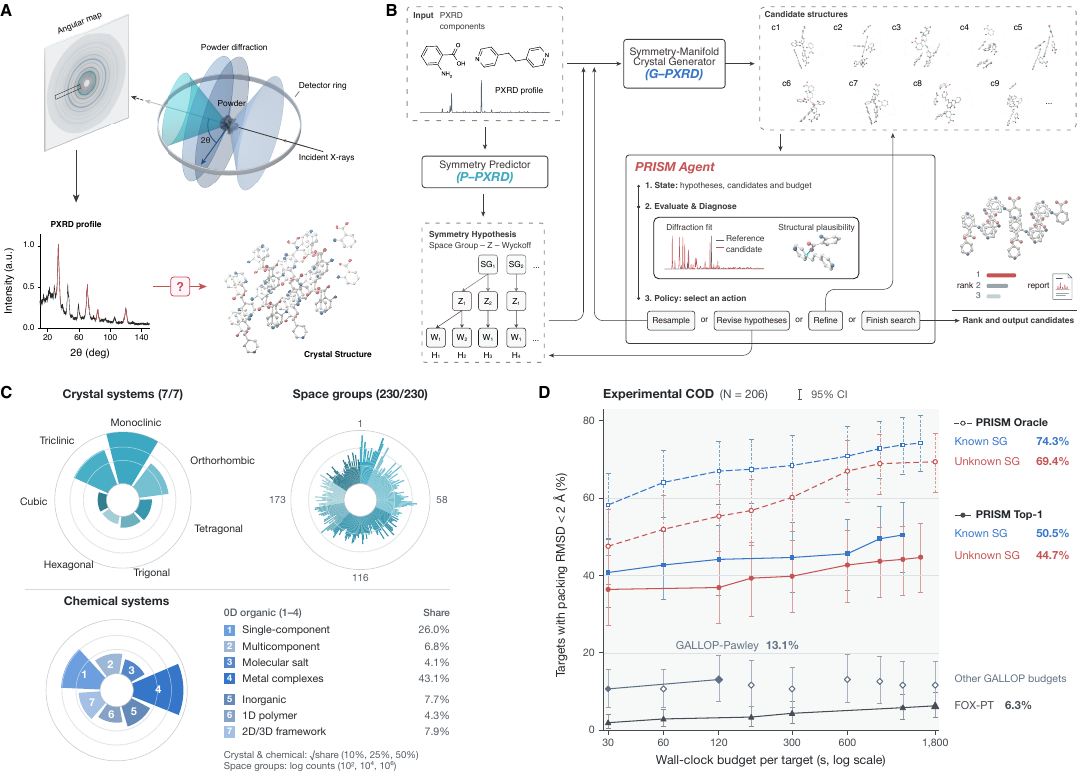}
\caption{\captionFigOne}\label{fig:fig1}
\par\vspace{0.5em}\hrule height0.5pt
\end{figure}

To unify chemically disparate crystal classes within a single physically verifiable solver, PRISM decomposes powder structure determination into discrete crystallographic hypothesis inference, continuous symmetry-constrained structure generation and closed-loop physical diagnosis (Fig.~\ref{fig:fig1}B).
Rather than maintaining separate architectures for different material families, PRISM represents all solids on a common symmetry-reduced geometric manifold covering all seven crystal systems and all 230 international space groups~\citep{aroyo2016itc}: flexible zero-dimensional (0D) molecular solids enter as two-dimensional molecular graphs, inorganic lattices as reduced stoichiometries, and one- to three-dimensional (1D--3D) polymers and frameworks as reticular periodic quotient topologies~\citep{yaghi2003reticular} (Methods, `Crystallographic symmetry manifold and unified chemical representation').
Its two deep-learning modules are trained on 1,151,473 identity-deduplicated crystals compiled from 17 experimental and computational repositories (led by six primary sources~\citep{groom2016csd,grazulis2012cod,talirz2020materialscloud,chung2019coremof,ongari2019curatedcof,kim2017hoip}), spanning seven chemical classes from single-component organic molecules and metal complexes to inorganic lattices and porous frameworks across all 230 space groups using multi-axis stratified balancing (Fig.~\ref{fig:fig1}C; Methods, `Unified crystal corpus, deduplication and multi-axis data balancing').
Compared against representative neural powder solvers and crystal generators (Table~\ref{tab:baselines}), PRISM uniquely combines flexible molecular conformation, extended periodicity, exact 230-space-group preservation, blind symmetry search and closed-loop physical verification.

\begin{table}[!tbp]
\centering
\caption{\textbf{Capabilities and architectural scope of representative powder-diffraction solvers and crystal generators.}}
\label{tab:baselines}
\vspace{0.3em}
\begingroup
\footnotesize
\setlength{\tabcolsep}{4pt}
\renewcommand{\arraystretch}{1.22}
\begin{tabular*}{\linewidth}{@{\extracolsep{\fill}}llcccc@{}}
\toprule
Method & Material scope & \shortstack[c]{Flexible\\0D mol.} & \shortstack[c]{230-SG\\manifold} & \shortstack[c]{Blind\\unk. SG} & \shortstack[c]{Physics\\closed loop} \\
\midrule
PXRDnet~\citep{guo2025pxrdnet} & Inorganic (nanocryst.) & \ding{55} & \ding{55} & \ding{51} & \ding{55} \\
Crystalyze~\citep{riesel2024crystalyze} & Inorganic (all-atom) & \ding{55} & \ding{55} & \ding{51} & \ding{55} \\
PXRDGen~\citep{li2025pxrdgen} & Inorganic (all-atom) & \ding{55} & \ding{55} & \ding{51} & \ding{55} \\
deCIFer~\citep{johansen2025decifer} & Inorganic (CIF tokens) & \ding{55} & \ding{55} & \ding{51} & \ding{55} \\
XtalNet~\citep{lai2025xtalnet} & Rigid MOFs (fixed SBUs) & \ding{55} & \ding{55} & \ding{51} & \ding{55} \\
Xrd2Mof~\citep{feng2026xrd2mof} & MOFs (coarse-grained) & \ding{55} & \ding{55} & \ding{51} & \ding{55} \\
Verifiable pXRD~\citep{chen2026verifiablepxrd} & Inorganic (LLM agent) & \ding{55} & \ding{55} & \ding{51} & \ding{51} \\
SALA~\citep{cai2026sala} & 0D molecular (no PXRD) & \ding{51} & \ding{51} & \ding{55} & \ding{55} \\
\midrule
\textbf{PRISM} & \textbf{0D, inorganic, 1D--3D} & \ding{51} & \ding{51} & \ding{51} & \ding{51} \\
\bottomrule
\end{tabular*}\par
\endgroup
\vspace{0.35em}
\par\noindent\begin{minipage}{\linewidth}\footnotesize
\ding{51}, natively supported; \ding{55}, not supported in the published architecture.
Flexible 0D mol. denotes joint generation of intramolecular conformation and periodic packing without fixed conformers; 230-SG manifold denotes strict enforcement of all 230 space-group operations and Wyckoff tangent subspaces during generation; blind unk. SG denotes structure determination without prior space-group labels; physics closed loop denotes iterative forward-diffraction residual diagnosis and hypothesis or geometry revision beyond open-loop candidate sampling.
\end{minipage}
\par\vspace{0.4em}\hrule height0.5pt
\end{table}
PRISM's two neural modules embed crystallographic symmetry and diffraction physics directly into their model architectures.
The multimodal symmetry predictor (\texttt{P-PXRD}; Extended Data Fig.~\ref{fig:extended-data-1}) infers physically admissible discrete hypotheses---specifying space group, formula-unit multiplicity $Z$ and Wyckoff site occupancies---by mirroring crystallography's deductive classification hierarchy rather than predicting independent labels~\citep{aroyo2016itc}.
Because crystal systems constrain Bravais lattices and Laue classes, which together with centrosymmetry partition the 230 space groups, and each space group in turn bounds $Z$ via unit-cell volume closure and limits Wyckoff placements under International Tables rules, \texttt{P-PXRD} fuses chemical-graph symmetry invariants with explicit diffraction descriptors---radial Patterson interatomic-distance profiles~\citep{patterson1934} and centrosymmetry-sensitive Wilson intensity statistics~\citep{wilson1949}---on a wavelength-independent momentum-transfer representation to enforce physical consistency from macroscopic classes down to individual Wyckoff orbits (Methods, `Deep symmetry predictor and manifold flow-matching generator').

\begin{extfigure}[!tbp]
\centering
\includegraphics[width=\linewidth]{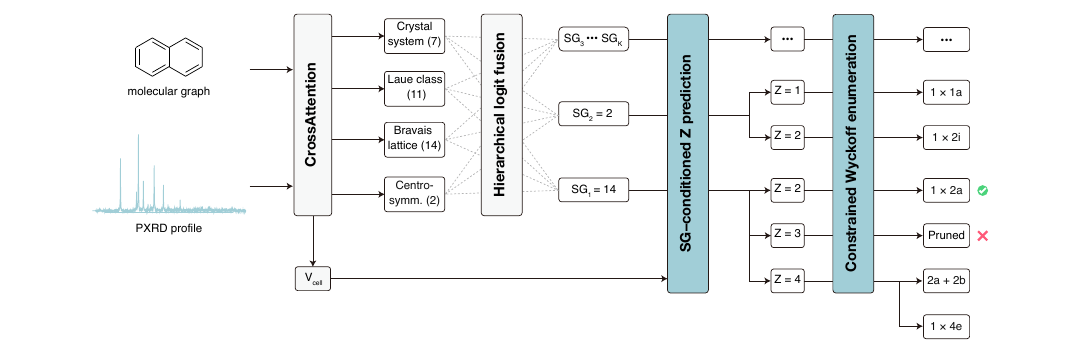}
\caption{\captionExtendedDataOne}\label{fig:extended-data-1}
\par\vspace{0.5em}\hrule height0.5pt
\end{extfigure}
Conditioned on each compiled hypothesis, the symmetry-manifold flow-matching generator (\texttt{G-PXRD}; Extended Data Fig.~\ref{fig:extended-data-2}) performs rectified flow matching~\citep{lipman2023flow,liu2023rectified,cai2026sala} strictly within the symmetry-reduced asymmetric unit and crystal-system lattice subspace, expanding the full periodic crystal by exact symmetry operations and pulling velocities back onto the admissible tangent space at every step.
Rather than encoding the observed scan only once before sampling, \texttt{G-PXRD} computes the evolving candidate's forward diffraction profile and directional Bragg peak combs at every integration step, enabling the learned velocity field to steer lattice metrics and atomic coordinates directly towards diffraction agreement while preserving covalent and steric geometry.

\begin{extfigure}[!tbp]
\centering
\includegraphics[width=\linewidth]{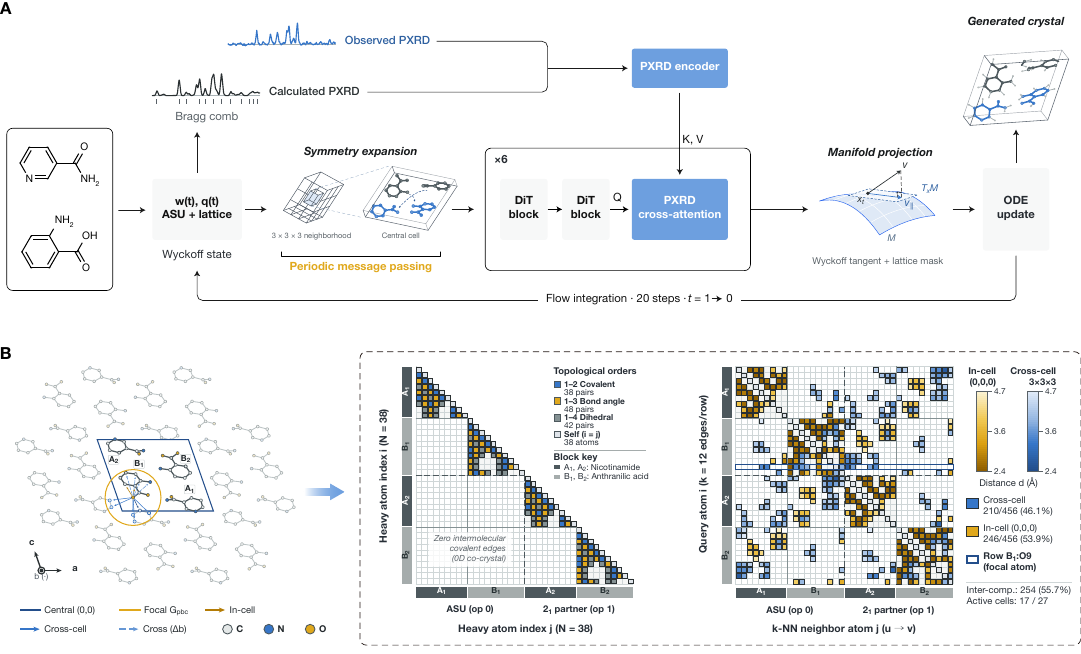}
\caption{\captionExtendedDataTwo}\label{fig:extended-data-2}
\par\vspace{0.5em}\hrule height0.5pt
\end{extfigure}
Orchestrating these two neural modules, PRISM's closed-loop agent maintains an explicit crystallographic search state tracking active hypotheses, generated candidates, physical diagnostics and remaining sampling budget across four strictly isolated operating modes---blind unknown space group, known space group, fixed lattice and full true symmetry (Fig.~\ref{fig:fig1}B; detailed agent architecture in Supplementary Information).
After each sampling round, a diagnostic engine evaluates every candidate strictly from forward diffraction physics and covalent--steric geometry without interatomic potentials, combining background-subtracted multi-scale intensity residuals (spanning broadened and native-resolution fits with bounded zero-point alignment) with topological clash and volume checks.
These physical observables separate geometric from conformational errors and classify each active hypothesis into actionable diagnostic regimes---such as extinction or centring conflict, lattice-locked conformational mismatch or convergence---to guide an evidence-driven allocation policy over the remaining budget.
Starting from broad screening across top-ranked hypotheses (Stage~0), the agent leverages peak-position residuals to anchor unit-cell parameters via differentiable Pawley fitting~\citep{pawley1981} (Stage~1) and triggers exact algebraic subgroup, supergroup or extinction-variant mutations on the 230-space-group graph~\citep{aroyo2016itc} whenever unexplained low-angle reflections persist (Stage~3).
Conversely, when Bragg positions align but relative intensities diverge, it redirects budget towards annealed flow warm-start resampling coupled with torsional basin hopping~\citep{wales1997basinhopping} (Stage~2), culminating in profile-gated, two-stage Rietveld refinement~\citep{rietveld1969} (Stage~4) that automatically shields noisy or high-background scans from overfitting.
Multi-checkpoint calibrated early stopping terminates search once diffraction and stereochemical convergence criteria are met, returning ranked candidate structures alongside a cross-space-group margin confidence score that quantifies whether the winning structure uniquely outperforms all competing symmetries (Methods, `Verifiable closed-loop agent, physical scoring and refinement', and Supplementary Information).

\subsection*{Diffraction cues localize discrete symmetry and steer crystal assembly}

\begin{figure}[!tbp]
\centering
\includegraphics[width=\linewidth]{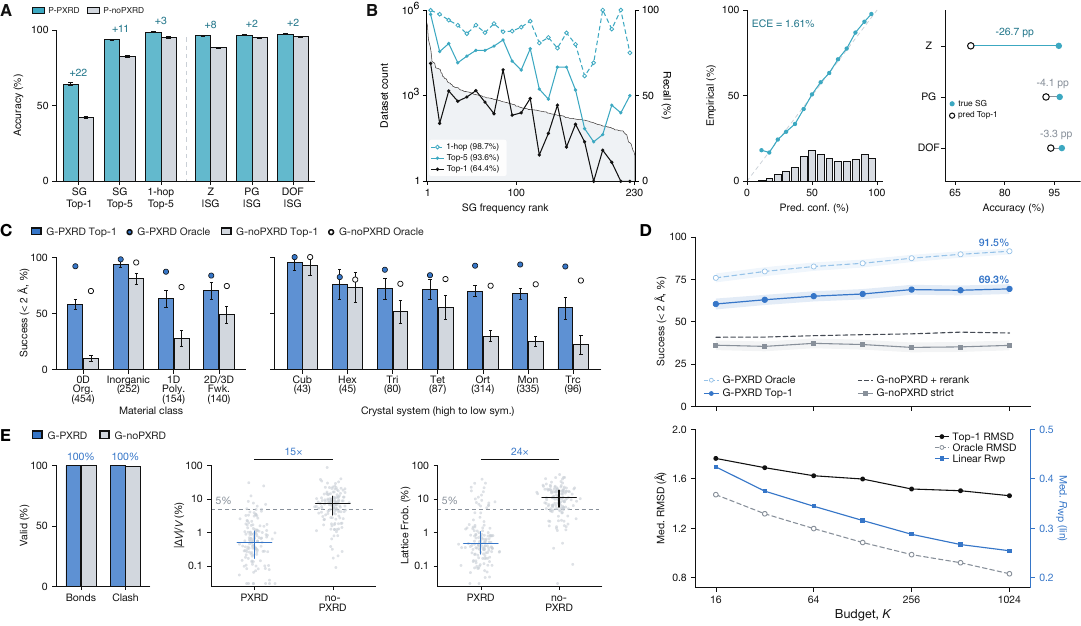}
\caption{\captionFigTwo}\label{fig:fig2}
\par\vspace{0.5em}\hrule height0.5pt
\end{figure}

To separate the capabilities of PRISM's two deep-learning modules from outer search heuristics, we first evaluated \texttt{P-PXRD} and \texttt{G-PXRD} independently (Fig.~\ref{fig:fig2}).
Across the full held-out test split ($N=11,574$; Fig.~\ref{fig:fig2}A), diffraction conditioning raises \texttt{P-PXRD} space-group Top-1 accuracy by $+22.0$ percentage points (pp) over a capacity-matched chemistry-only baseline (\texttt{P-noPXRD}; Methods, `Baseline methods and comparator protocols'), from 42.4\% to 64.4\%, and boosts Top-5 accuracy to 93.6\% ($+11.2$~pp).
Across the entire long-tailed frequency spectrum of all 230 space groups, 98.7\% of test crystals fall within the exact 1-hop crystallographic neighbourhood (maximal subgroup, minimal supergroup or extinction variant) of the top five predicted space groups, while predicted probabilities remain sharply calibrated (expected calibration error $\mathrm{ECE}=1.61\%$; Fig.~\ref{fig:fig2}B, left and middle).
This locality explains why algebraic transitions inside PRISM's closed loop can recover misranked and rare symmetries without searching all 230 groups exhaustively.
At the same time, conditional evaluation exposes why single-shot prediction alone is fragile: whereas \texttt{P-PXRD} accurately predicts $Z$ (96.4\%, $n=9,402$), site point group (96.6\%) and site degree of freedom (97.3\%) under the true space group, conditioning instead on the predicted Top-1 space group causes discrete symmetry errors to propagate sharply into $Z$ ($-26.7$~pp, to 69.7\%; Fig.~\ref{fig:fig2}B, right), underscoring the necessity of closed-loop hypothesis revision downstream.

We next isolated \texttt{G-PXRD} under true discrete symmetry on a 1,000-crystal stratified benchmark spanning all four major material families (454 0D organic, 252 inorganic, 154 1D polymer and 140 2D/3D framework crystals; Methods, `Evaluation benchmarks, experimental conventions and statistical analysis').
Throughout this study, a crystal is declared solved (Top-1) when the highest-ranked candidate reproduces the reference $2\times2\times2$ periodic supercell within 2~\AA\ heavy-atom packing root-mean-square deviation (RMSD)~\citep{kabsch1976,chisholm2005compack}; to separate structural generation quality from final ranking, we also report the pool oracle---the fraction of targets containing at least one $<2$~\AA\ candidate anywhere in the search pool.
At sampling budget $K=1,024$ (Fig.~\ref{fig:fig2}C), per-step forward diffraction feedback lifts \texttt{G-PXRD} to 69.3\% Top-1 accuracy and 91.5\% pool oracle, nearly doubling the matched unconditioned generator (\texttt{G-noPXRD}: 36.0\% strict Top-1, 43.3\% diffraction-reranked, 77.4\% oracle).
The largest relative leap occurs in the hardest flexible-molecule regime, where diffraction guidance increases 0D organic Top-1 resolution 5.7-fold (from 10.1\% to 57.7\%; 91.9\% oracle), alongside strong performance on inorganics (93.7\%), 1D polymers (63.0\%) and 2D/3D frameworks (70.0\%), and across all seven crystal systems from cubic (95.3\%) down to triclinic cells (55.2\% versus 21.9\% unconditioned).

Scaling sampling budget from $K=16$ to $K=1,024$ raises \texttt{G-PXRD} Top-1 steadily from 60.4\% to 69.3\% (with strictly monotonic oracle scaling from 75.8\% to 91.5\%) while reducing median Top-1 packing RMSD from 1.76 to 1.46~\AA\ alongside steadily decreasing linear $R_{\mathrm{wp}}$ (Fig.~\ref{fig:fig2}D).
Because every flow-matching step remains strictly on the symmetry manifold under geometric supervision, generated candidates preserve near-ideal stereochemistry (99.9\% bond-valid, 100.0\% clash-free), while real-time Bragg-comb alignment reduces lattice errors by more than an order of magnitude---cutting median relative unit-cell volume error 15-fold (7.19\% to 0.49\%) and aligned lattice Frobenius error 24-fold (10.84\% to 0.46\%; Fig.~\ref{fig:fig2}E).

\subsection*{Structure resolution scales across complexity and harnesses external symmetry}

\begin{figure}[!tbp]
\centering
\includegraphics[width=\linewidth]{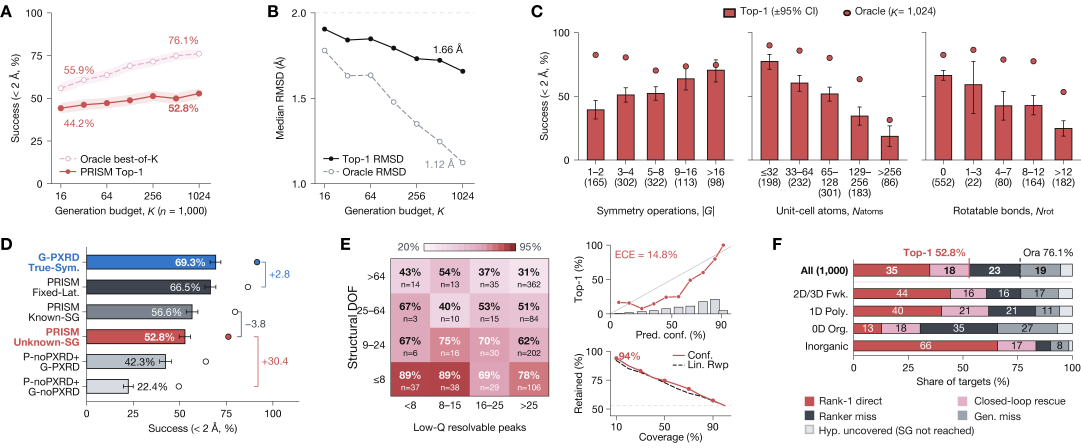}
\caption{\captionFigThree}\label{fig:fig3}
\par\vspace{0.5em}\hrule height0.5pt
\end{figure}

Integrating \texttt{P-PXRD}, \texttt{G-PXRD} and the closed-loop agent, we next evaluated full end-to-end resolution on the 1,000-crystal benchmark to quantify blind scaling laws, structural-complexity trends, external symmetry leverage and operational boundaries (Fig.~\ref{fig:fig3}).
As candidate budget increases from $K=16$ to $K=1,024$, blind unknown-space-group PRISM improves steadily from 44.2\% to 52.8\% Top-1 (with strictly monotonic pool oracle scaling from 55.9\% to 76.1\%), driving median Top-1 packing RMSD from 1.91 to 1.66~\AA\ and median oracle RMSD from 1.78 to 1.12~\AA\ (Fig.~\ref{fig:fig3}A,B).
At $K=1,024$, nearly one-third of all targets (31.9\%) are resolved within 1.0~\AA\ (and 23.4\% within 0.5~\AA), providing starting models directly suitable for routine final Rietveld completion.

Stratifying blind accuracy at $K=1,024$ across three physical complexity axes clarifies what governs inversion difficulty (Fig.~\ref{fig:fig3}C).
When grouped by the number of symmetry operations in the reference unit cell ($|G|$, including identity and lattice-centring translations; Methods, `Evaluation benchmarks, experimental conventions and statistical analysis'), blind Top-1 accuracy climbs monotonically from 39.4\% in the lowest-symmetry cells ($1\text{--}2$ operations) to 70.4\% in high-symmetry cells ($>16$).
Notably, pool oracle remains high even in the lowest-symmetry bin (82.4\% versus 74.5\% for $|G|>16$), demonstrating that stronger symmetry primarily simplifies candidate ranking and conformational disambiguation rather than limiting whether the generator reaches the right packing basin.
Accuracy likewise scales smoothly with unit-cell size---from 77.3\% for compact cells ($\le 32$ heavy atoms) to 18.6\% above 256 atoms---and with molecular flexibility, declining from 66.3\% in rigid solids (zero rotatable bonds) to 24.7\% beyond 12 rotatable bonds.

To test how complementary experimental symmetry constraints amplify inversion success without retraining, we evaluated PRISM along a progressive information and symmetry ladder (Fig.~\ref{fig:fig3}D).
Relative to blind chemistry-only generation (\texttt{P-noPXRD + G-noPXRD}, 22.4\% Top-1), adding diffraction-guided generation raises accuracy to 42.3\%, and full blind PRISM reaches 52.8\% ($+30.4$~pp total gain).
Injecting progressively richer external symmetry produces immediate monotonic returns: supplying only the space group (\texttt{Known-SG}) lifts Top-1 to 56.6\%, supplying an indexed unit cell (\texttt{Fixed-Lat.}) raises Top-1 to 66.5\%, and supplying full discrete symmetry without clamping the cell (\texttt{True-Sym.}) attains 69.3\% Top-1 and 91.5\% oracle ($+16.5$~pp over blind search).
Interestingly, unconstrained \texttt{True-Sym.} surpasses hard-clamped \texttt{Fixed-Lat.} by $+2.8$~pp because letting the unit cell co-evolve gently along the flow-matching trajectory prevents early steric bottlenecks during packing.
For experimentalists, this ladder translates partial symmetry from 3D ED~\citep{gruene2021ed}, synchrotron indexing, solid-state NMR~\citep{paruzzo2018chemical} or second-harmonic generation directly into substantially higher inversion success.

To help practitioners anticipate where PRISM succeeds and judge when individual solutions are trustworthy, we constructed a two-dimensional applicability map alongside automated confidence triage (Fig.~\ref{fig:fig3}E).
Across independent positional degrees of freedom (DOF) and low-$Q$ resolvable peaks, low-DOF crystals ($\le 8$ DOF) achieve 69--89\% solve rates across all peak regimes, whereas dense high-DOF crystals ($>64$ DOF and $>25$ peaks, $n=362$) define the current frontier at 31\%.
Ranking predictions by cross-space-group margin confidence ($\mathrm{ECE}=14.8\%$) lifts selective Top-1 precision to 94.0\% at 10\% coverage and 74.6\% at 50\%, outperforming raw linear $R_{\mathrm{wp}}$ across nearly all coverage levels (92.0\% and 72.8\%).
Finally, exact five-way outcome attribution across all 1,000 crystals and the four material classes pinpoints where future gains lie (Fig.~\ref{fig:fig3}F): of the 52.8\% solved targets, 34.8\% succeed directly on the initial Rank-1 hypothesis while 18.0\% are rescued by closed-loop multi-hypothesis search (totalling 83.3\% on inorganics, 61.7\% on 1D polymers, 60.7\% on 2D/3D frameworks and 30.4\% on 0D organics).
Crucially, nearly half of all unsolved targets (23.3\% overall, and 35.5\% in 0D organics where pool oracle reaches 65.9\%) already contain a valid $<2$~\AA\ crystal inside the generated pool that diffraction-only scoring fails to prioritize, compared with 18.6\% generator misses and just 5.3\% uncovered space groups.

\subsection*{Causal diffraction reasoning distinguishes polymorphs and adapts to degradation}

\begin{figure}[!tbp]
\centering
\includegraphics[width=\linewidth]{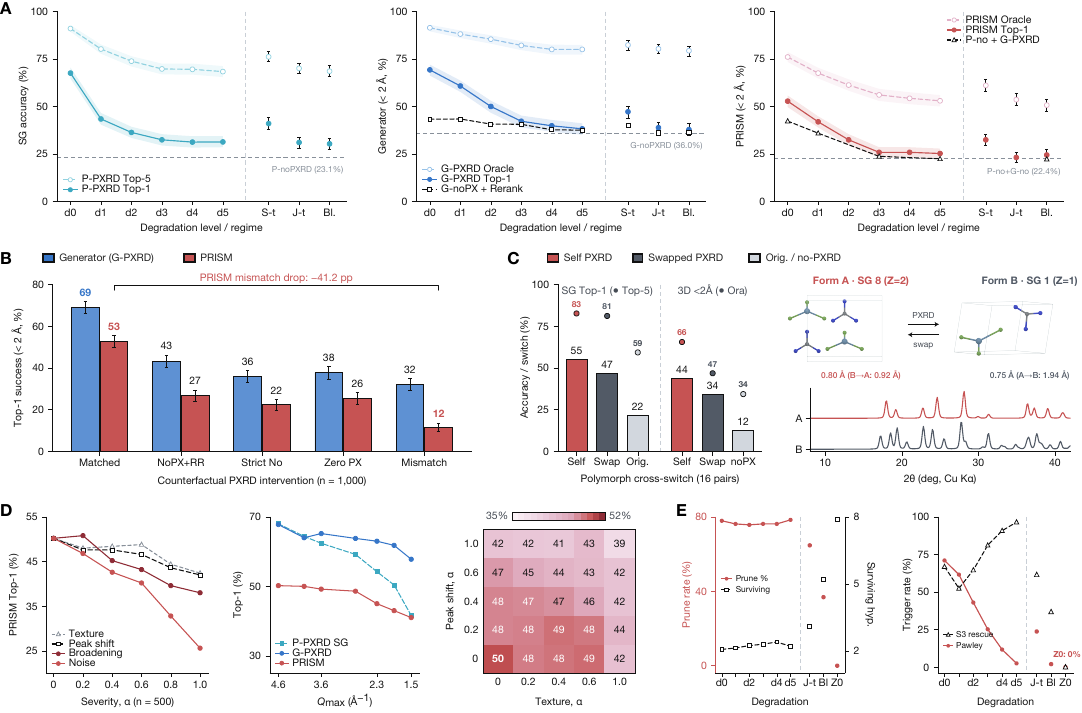}
\caption{\captionFigFour}\label{fig:fig4}
\par\vspace{0.5em}\hrule height0.5pt
\end{figure}

A critical test for any deep-learning inverse solver is whether it genuinely reasons from diffraction evidence rather than memorizing chemical priors, and how gracefully its modules respond as pattern quality deteriorates (Fig.~\ref{fig:fig4}).
We first stressed \texttt{P-PXRD}, \texttt{G-PXRD} and end-to-end PRISM across six composite distortion tiers scaling noise, broadening, zero-point shift and texture from clean (\texttt{d0}) to severe (\texttt{d5}), alongside three extreme out-of-distribution regimes---single-tail (\texttt{S-t}, one extreme artefact), joint-tail (\texttt{J-t}, multiple extreme artefacts simultaneously) and near-zero-information blind (\texttt{Bl.}, virtually no resolvable peaks; Fig.~\ref{fig:fig4}A; Methods, `Evaluation benchmarks, experimental conventions and statistical analysis').
All three modules degrade smoothly without brittle failure: from \texttt{d0} to \texttt{d5}, \texttt{P-PXRD} space-group Top-1 transitions from 67.6\% to 31.3\% (remaining above the 23.1\% chemistry-only floor), \texttt{G-PXRD} declines from 69.3\% to 38.2\% before converging cleanly onto its unconditioned baseline (36.0\%) in the blind regime (37.8\%), and full PRISM moves smoothly from 52.8\% to 25.2\%, staying above unconditioned search (22.4\%) at every informative tier.

Counterfactual spectrum interventions establish direct causal reliance on the diffraction profile (Fig.~\ref{fig:fig4}B).
Replacing the matched scan with a zeroed blank input (\texttt{Zero PX}) returns \texttt{G-PXRD} (37.8\%) and PRISM (25.5\%) closely to their strict unconditioned baselines (36.0\% and 22.4\%); crucially, supplying a randomly mismatched spectrum (\texttt{Mismatch}) pushes PRISM 41.2~pp downward to 11.6\%---far below the unconditioned floor---demonstrating that hypothesis search, flow-matching trajectories and physical scoring faithfully obey the experimental evidence.
Polymorph cross-switching provides an even sharper causal probe, because two polymorphs share identical chemical graphs and can be distinguished only by diffraction physics (Fig.~\ref{fig:fig4}C).
Across 16 compositionally identical pairs (32 directed swaps), pairing Polymorph~A's graph with Polymorph~B's powder pattern steers \texttt{P-PXRD} to the swapped space group in 46.9\% of swaps (81.2\% Top-5, versus 21.9\% retention of the native form) and enables end-to-end PRISM to reconstruct the target polymorph within 2~\AA\ in 34.4\% of swaps (46.9\% oracle; four bidirectional pairs), nearly tripling the 12.5\% no-PXRD baseline.
Excluding one chiral enantiomorphic pair (mathematically indistinguishable by one-dimensional PXRD) and five periodic pairs with topology-bound quotient cells raises cross-switching across the remaining 10 strictly resolvable 0D non-enantiomorphic pairs to 40.0\% Top-1 and 60.0\% oracle, illustrated by bidirectional switching on the hybrid perovskite pair \texttt{hoip\_kim2017:0048/0049} (Fig.~\ref{fig:fig4}C, right).

Because real experimental artefacts degrade structural information through separate physical mechanisms---noise obscures weak reflections, broadening merges adjacent peaks, sample displacement shifts peak positions, preferred orientation~\citep{dollase1986} warps relative intensities and finite detector geometry truncates high-$Q$ coverage---we perturbed each factor independently across 500 crystals ($K=256$; Fig.~\ref{fig:fig4}D).
From a 50.2\% clean baseline, counting and background noise ($\alpha=1.0$) produces the sharpest drop (to 25.6\%), followed by peak broadening (38.0\%), zero-point shift (42.0\%) and preferred-orientation texture (42.4\%); combining full peak shift and texture still retains 38.6\% Top-1, showing sub-additive resilience aided by explicit zero-point calibration.
Truncating momentum-transfer coverage $Q_{\max}$ from 4.6 down to 2.3~\AA$^{-1}$ ($d_{\min}\approx 2.7\,\text{\AA}$) lowers accuracy only mildly (retaining 63.0\% for \texttt{G-PXRD} and 45.0\% for PRISM, and still 57.8\% and 41.0\% at 1.5~\AA$^{-1}$), indicating that low- and mid-$Q$ reflections supply the primary geometric skeleton for manifold navigation.
Finally, telemetry from the closed-loop controller confirms rational adaptation as diffraction evidence weakens (Fig.~\ref{fig:fig4}E): from clean (\texttt{d0}) to blind (\texttt{Bl.}) and zero-input (\texttt{Z0}) scans, hypothesis pruning relaxes smoothly from 77.9\% to 36.8\% and 0.0\% (expanding mean surviving hypotheses from 2.06 to 7.90 to avoid premature commitment), Pawley anchoring tapers from 71.0\% to 0.0\%, and Stage~3 algebraic rescue ramps from 66.9\% to 96.5\% under severe distortion (\texttt{d5}) before disabling cleanly (0.0\%) when no signal is present.

\subsection*{Closed-loop verification rescues misranked symmetries and enables expert steering}

\begin{figure}[!tbp]
\centering
\includegraphics[width=\linewidth]{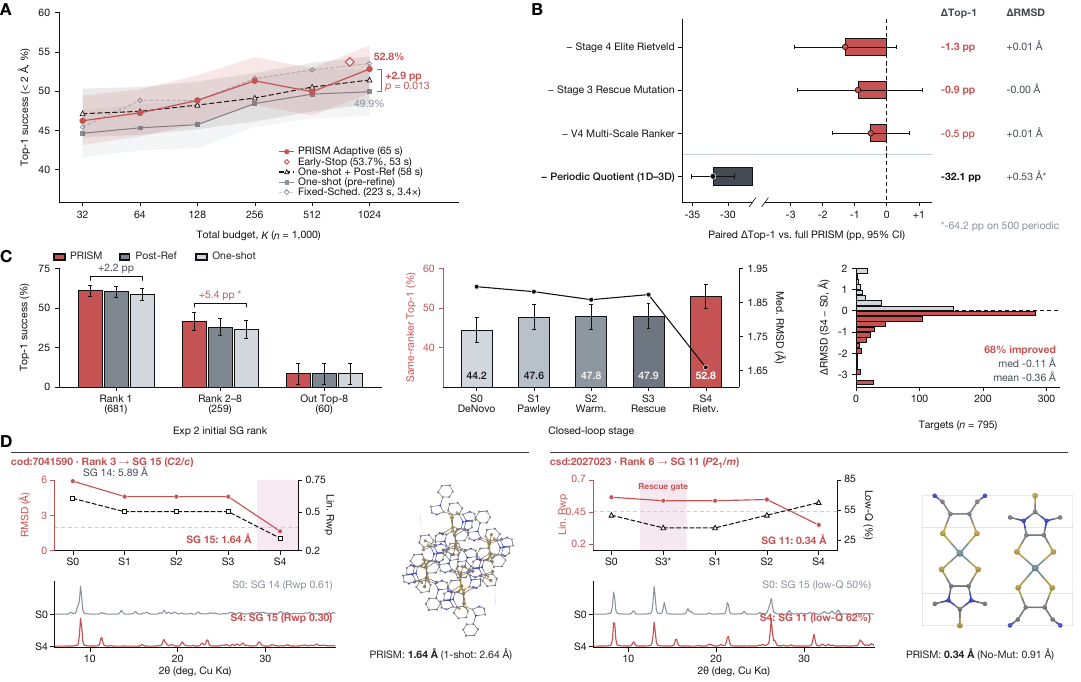}
\caption{\captionFigFive}\label{fig:fig5}
\par\vspace{0.5em}\hrule height0.5pt
\end{figure}

Because \texttt{G-PXRD} already embeds real-time forward diffraction feedback inside every sampling trajectory, we isolated the incremental value of PRISM's outer closed-loop agent by benchmarking it against iso-budget open-loop and fixed-schedule controls sharing identical neural weights and physical ranking on the 1,000-crystal benchmark (Fig.~\ref{fig:fig5}A; Methods, `Baseline methods and comparator protocols').
At $K=1,024$, \texttt{PRISM Adaptive} (52.8\% in 65~s) significantly outperforms single-pass \texttt{One-shot} (49.9\%; $+2.9$~pp, exact McNemar $p=0.013$, 79 wins versus 50 losses) and edges ahead of \texttt{One-shot + Post-Ref} (51.4\%, 58~s; $+1.4$~pp, $p=0.250$).
Combining adaptive search with calibrated early stopping (\texttt{PRISM Early-Stop}) terminates search early on 53.8\% of targets, delivering the strongest accuracy--runtime trade-off at 53.7\% Top-1 in 53~s---surpassing both open-loop controls in accuracy and speed while running 4.2$\times$ faster than unpruned \texttt{Fixed-Schedule} search (53.5\%, 223~s).
Five-seed replication on a 250-crystal panel confirms consistent gains across random initializations ($50.9\% \pm 2.8\%$ versus $49.1\% \pm 1.2\%$ for \texttt{Post-Ref} and $47.9\% \pm 1.3\%$ for \texttt{One-shot}).

Paired leave-one-out ablations pinpoint which mechanisms drive this closed-loop gain (Fig.~\ref{fig:fig5}B).
Removing Stage~4 elite Rietveld refinement reduces Top-1 by $-1.3$~pp, disabling Stage~3 algebraic space-group mutations reduces Top-1 by $-0.9$~pp, and replacing the background-subtracted multi-scale ranker reduces Top-1 by $-0.5$~pp.
Separately, removing reticular periodic quotient connectivity for extended 1D--3D networks collapses overall accuracy by $-32.1$~pp ($-64.2$~pp across the 500 periodic-connectivity crystals, including periodic inorganic networks, from 73.8\% to 9.6\%), demonstrating that periodic topology encoding is critical for assembling infinite frameworks.
Ablating earlier stages also reveals an exploitation--diversity trade-off: whereas Pawley anchoring and warm-start resampling sharpen pre-refinement accuracy (from 50.4\% and 51.1\% to 51.5\%), relaxing early hypothesis pruning carries a wider set of rival hypotheses into Stage~4 refinement (reaching 52.9\% and 54.3\% post-refinement), pointing towards softer pruning schedules.

Stratifying closed-loop gains by the true space group's initial predictor rank identifies precisely where iterative verification yields the greatest payoff (Fig.~\ref{fig:fig5}C, left).
When \texttt{P-PXRD} already places the true space group at Rank~1 ($n=681$), PRISM holds a modest $+2.2$~pp lead over \texttt{One-shot}; when the initial prior misranks the true space group at Rank~2--8 ($n=259$), however, closed-loop budget reallocation delivers a statistically significant $+5.4$~pp leap (41.7\% versus 36.3\%, $p=0.029$; $+3.9$~pp over \texttt{Post-Ref}).
Across PRISM's five stages, Top-1 accuracy climbs monotonically from 44.2\% after Stage~0 de novo generation (median RMSD 1.90~\AA) to 52.8\% after Stage~4 Rietveld refinement (1.66~\AA), strictly improving 68.4\% of 795 paired finite-RMSD targets (median $\Delta\mathrm{RMSD}=-0.11\,\text{\AA}$, mean $-0.36\,\text{\AA}$; Fig.~\ref{fig:fig5}C, middle and right).
Two crystal-level trajectories show how diffraction residuals steer this recovery (Fig.~\ref{fig:fig5}D): on the 1D coordination polymer \texttt{cod:7041590} (true space group~15, initially Rank~3), Pawley anchoring and Rietveld refinement promote space group~15 from an initial Rank-1 error at 5.89~\AA\ to 1.64~\AA\ (where \texttt{One-shot} fails at 2.64~\AA); on the metal complex \texttt{csd:2027023} (true space group~11, initially Rank~6), low-$Q$ peak matching and closed-loop hypothesis reallocation promote space group~11 over the initial space group~15 leader to 0.34~\AA\ (versus 0.91~\AA\ without mutation and 2.02~\AA\ for \texttt{Post-Ref}).

Crucially, this transparent closed-loop design also exposes natural entry points for domain experts to intervene in and optimize difficult structure determinations.
Because every search round operates over explicit crystallographic hypotheses and inspectable physical diagnostics rather than opaque latent vectors, a crystallographer can lock an externally indexed unit cell, restrict transitions to Sohncke chiral space groups for enantiopure compounds, or seed a suspected subgroup or $Z$ assignment directly into the active pool before resuming generation.
Likewise, the pruning trade-off in Fig.~\ref{fig:fig5}B and stage-level diagnostics in Fig.~\ref{fig:fig5}D allow practitioners to tailor search policies to challenging low-symmetry powders---relaxing early hypothesis pruning to carry competing symmetries into Stage~4 refinement, inspecting unexplained low-$Q$ reflections to guide a symmetry branch, or exporting the compact candidate pool for orthogonal energetic or spectroscopic screening.

\subsection*{PRISM solves unseen experimental powder patterns with self-auditing confidence}

\begin{figure}[!tbp]
\centering
\includegraphics[width=\linewidth]{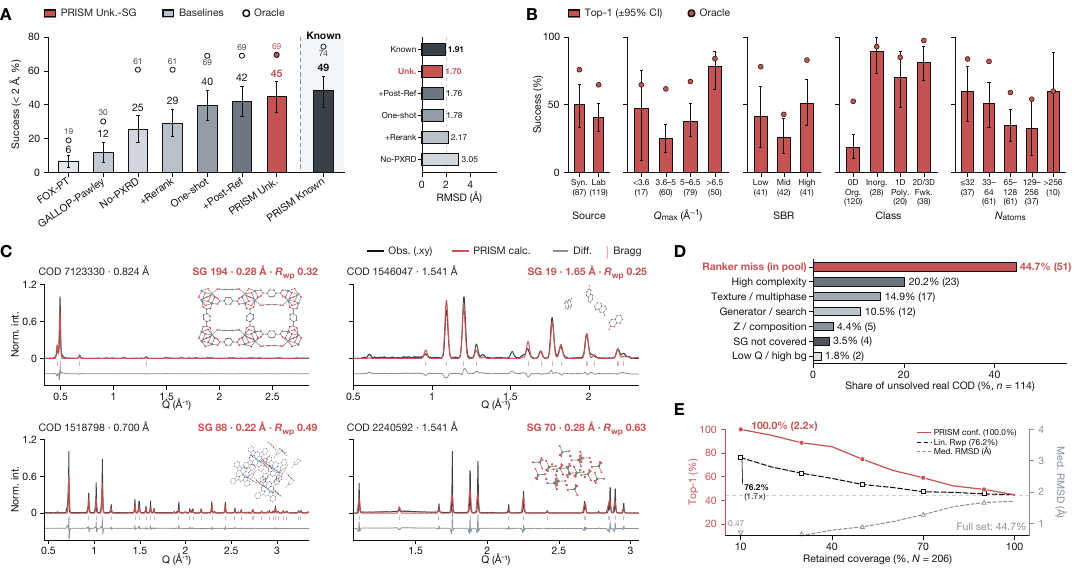}
\caption{\captionFigSix}\label{fig:fig6}
\par\vspace{0.5em}\hrule height0.5pt
\end{figure}

Simulated scans---even under severe synthetic distortion---cannot reproduce every complexity of real diffractometry, sample preparation and amorphous background.
To evaluate real-world transfer under strict zero-leakage conditions, we benchmarked PRISM on 206 unseen experimental powder patterns from COD (87 synchrotron and 119 laboratory scans spanning all four material families; measured $Q_{\max}\in[2.18, 12.88]\,\text{\AA}^{-1}$, median $5.41\,\text{\AA}^{-1}$) under an equal 1,800~s per-target wall-clock budget, preserving raw experimental backgrounds, broadening, zero-point shifts and preferred orientation (Figs.~\ref{fig:fig1}D and~\ref{fig:fig6}; Methods, `Baseline methods and comparator protocols' and `Evaluation benchmarks, experimental conventions and statistical analysis').
Across prespecified wall-clock budgets from 30 to 1,800~s (Fig.~\ref{fig:fig1}D), blind unknown-space-group PRISM already solves 36.4\% of real patterns within 30~s (47.6\% pool oracle) and climbs steadily along its non-dominated frontier to 44.7\% Top-1 (92/206, first reached at 1,500~s) and 69.4\% pool oracle (143/206).
By contrast, classical parallel tempering (\texttt{FOX-PT}~\citep{favrenicolin2002fox}) rises from 1.9\% at 30~s to 6.3\% at 1,800~s (18.9\% oracle), while accelerated \texttt{GALLOP-Pawley}~\citep{spillman2021gallop} peaks at 13.1\% at 120~s (11.7\% at 1,800~s; 30.1\% oracle).
Even within 30~s, blind PRISM nearly triples \texttt{GALLOP-Pawley}'s peak accuracy; at 1,800~s, it outperforms \texttt{GALLOP-Pawley} 3.8-fold (76 wins versus 8 losses, exact McNemar $p=5.0\times 10^{-15}$) and \texttt{FOX-PT} 7.1-fold (83 wins versus 4 losses, $p=3.0\times 10^{-20}$).
At the 1,800~s endpoint (Fig.~\ref{fig:fig6}A), comparing neural controls confirms every module's real-world contribution: accuracy advances from unconditioned \texttt{No-PXRD} (25.2\%, median valid RMSD 3.05~\AA) and \texttt{+Rerank} (29.1\%) to diffraction-guided \texttt{One-shot} (39.8\%), \texttt{+Post-Ref} (41.7\%) and full closed-loop \texttt{PRISM Unk.} (44.7\%, 1.70~\AA; $+19.4$~pp over \texttt{No-PXRD}, $p=1.5\times 10^{-9}$, and $+4.9$~pp over \texttt{One-shot}, $p=0.076$).
Supplying only the experimental space group without retraining (\texttt{PRISM Known}) shifts the entire time frontier upward, peaking at 50.5\% (104/206) at 1,200~s (Fig.~\ref{fig:fig1}D) and concluding at 48.5\% (100/206; 74.3\% oracle; Fig.~\ref{fig:fig6}A).

Stratifying blind experimental performance reveals broad generalization across instruments alongside sharp contrasts across chemical complexity (Fig.~\ref{fig:fig6}B).
Blind PRISM solves 50.6\% of synchrotron scans (75.9\% oracle; 52.9\% known-SG) and 40.3\% of laboratory scans (64.7\% oracle; 45.4\% known-SG), climbing to 78.0\% blind (84.0\% oracle) for high-resolution scans ($Q_{\max}>6.5\,\text{\AA}^{-1}$, $n=50$) and 51.2\% (82.9\% oracle) in the high signal-to-background tertile across the 124 total-count scans.
Across material classes, blind Top-1 reaches 89.3\% on real inorganics ($n=28$; 92.9\% oracle), 81.6\% on 2D/3D frameworks ($n=38$; 97.4\% oracle) and 70.0\% on 1D polymers ($n=20$; 85.0\% oracle), while remaining strong across compact unit cells ($\le 64$ atoms).
By contrast, real 0D organic molecular powders ($n=120$) exhibit a pronounced generation--ranking gap: blind PRISM already generates a valid $<2$~\AA\ crystal inside the candidate pool for 52.5\% of targets, yet diffraction-only ranking selects it at Top-1 in 18.3\% of cases.
Four all-blind reconstructions spanning all four material families confirm faithful diffraction fitting and accurate 3D atomic recovery across synchrotron and laboratory instruments (Fig.~\ref{fig:fig6}C): the zirconium metal--organic framework \texttt{COD 7123330} ($\mathrm{C_{24}H_{12}O_{16}Zr_3}$, synchrotron $0.824\,\text{\AA}$, space group~194, 0.28~\AA, $R_{\mathrm{wp}}=0.32$), laboratory coumarin \texttt{COD 1546047} ($\mathrm{C_9H_6O_2}$, $1.541\,\text{\AA}$, space group~19, 1.65~\AA, $R_{\mathrm{wp}}=0.25$), the 1D diruthenium--cobalt coordination polymer \texttt{COD 1518798} ($\mathrm{C_{42}H_{28}CoN_{10}O_8Ru_2}$, $0.700\,\text{\AA}$, space group~88, 0.22~\AA, $R_{\mathrm{wp}}=0.49$) and laboratory anhydrous barium perchlorate \texttt{COD 2240592} ($\mathrm{Ba(ClO_4)_2}$, $1.541\,\text{\AA}$, space group~70, 0.28~\AA, $R_{\mathrm{wp}}=0.63$).

Partitioning all 114 unsolved real patterns into seven mutually exclusive physical causes confirms that ranking, rather than generation, represents the dominant remaining bottleneck (Fig.~\ref{fig:fig6}D): in-pool diffraction-only ranker misses account for 44.7\% (51/114) of failures, followed by high structural complexity (20.2\%, 23/114) and preferred-orientation texture~\citep{dollase1986} or multiphase artefacts (14.9\%, 17/114), whereas clean generator misses (10.5\%), $Z$ or compositional blind spots (4.4\%), uncovered space groups (3.5\%) and low-$Q_{\max}$ truncation or high background (1.8\%) play secondary roles.
Finally, evaluating selective prediction across all 206 COD patterns demonstrates that PRISM can reliably audit its own real-world predictions without ground truth (Fig.~\ref{fig:fig6}E).
Ranking predictions by cross-space-group margin confidence achieves 100.0\% Top-1 accuracy at 10\% coverage (21/21 solved; 2.2$\times$ enrichment; median RMSD 0.47~\AA), 95.1\% at 20\% coverage (0.47~\AA) and 74.8\% at 50\% coverage, substantially outperforming raw linear $R_{\mathrm{wp}}$ (76.2\%, 68.3\% and 53.4\%, respectively).
This self-auditing signal enables PRISM to pass high-confidence experimental solutions directly to final Rietveld completion while routing ambiguous scans to targeted complementary symmetry characterization.
\section*{Discussion}

PRISM demonstrates that universal crystal structure determination from powder diffraction need not trade chemical generality for physical transparency.
By coupling a multimodal crystallographic symmetry predictor with a symmetry-manifold flow-matching generator inside a verifiable closed loop, PRISM unifies flexible organic molecules, molecular salts, metal complexes, inorganic solids, one-dimensional polymers and porous frameworks within a single solver spanning all 230 space groups.
Embedding exact forward diffraction physics both inside the generative trajectory and within an outer diagnostic controller turns diffraction residuals into interpretable decision handles, while decoupling discrete symmetry from continuous atomic generation provides a direct, retraining-free interface for experimentalists to inject external symmetry constraints from complementary probes such as 3D electron diffraction~\citep{gruene2021ed}, synchrotron indexing, solid-state NMR~\citep{paruzzo2018chemical} or second-harmonic generation.

A central scientific insight emerging from our evaluation is the stark separation between structural generation and candidate ranking, exposed by comparing Top-1 accuracy against pool oracle coverage.
Across both synthetic and real experimental benchmarks, PRISM's symmetry-manifold generator already reaches the correct packing basin with striking reliability, even on real flexible 0D organic powders where over half of candidate pools contain a valid $<2$~\AA\ crystal.
Yet Top-1 accuracy still trails oracle substantially on flexible organic solids, where in-pool diffraction-ranking misses and preferred-orientation texture~\citep{dollase1986} or multiphase distortions together account for nearly 60\% of all unsolved real patterns.
This gap reflects an intrinsic physical limitation of one-dimensional powder data: under peak overlap, preferred orientation and background noise, distinct conformational or packing candidates can yield nearly indistinguishable intensity profiles, limiting raw profile residuals such as $R_{\mathrm{wp}}$ as a standalone discriminator.
Effective screening therefore requires metrics that capture physical identifiability rather than fit magnitude alone, as confirmed by PRISM's cross-space-group separation margin reaching 100.0\% Top-1 precision at 10\% coverage (and 95.1\% at 20\%) on unseen real patterns.
Looking ahead, because PRISM's generator already outputs compact, stereochemically clean candidate pools, pairing these pools downstream with orthogonal physical discriminators---such as lattice-energy ranking from universal interatomic potentials or dispersion-corrected density functional theory~\citep{hoja2019reliable,firaha2023realworld}, explicit March--Dollase texture refinement~\citep{dollase1986}, or solid-state NMR chemical-shift matching~\citep{paruzzo2018chemical}---offers a direct, modular path to convert high oracle coverage into routine Top-1 resolution without altering the core solver.

Our systematic diagnostics also clarify the technical boundaries that define future development.
For extended 1D--3D polymers and frameworks, high accuracy currently relies on specifying reticular periodic quotient connectivity~\citep{yaghi2003reticular}; removing this topological input severely degrades performance on periodic crystals, underscoring that \textit{ab initio} discovery of unknown infinite framework nets purely from stoichiometry and powder diffraction remains an open challenge.
Within the search controller itself, our stage-wise ablations uncover an exploitation--diversity trade-off in which aggressive early pruning occasionally eliminates competing hypotheses that would otherwise prevail after final Rietveld refinement, pointing towards softer, uncertainty-aware pruning schedules.
Accuracy also declines in the largest unit cells ($>256$ atoms) and most flexible molecules ($>12$ rotatable bonds), and our 2~\AA\ packing metric evaluates starting-model readiness for final Rietveld completion rather than sub-0.05~\AA\ refined atomic precision.
Extending both the forward operator and symmetry manifold to multiphase mixtures, partial site occupancy, explicit hydrogen positions and anisotropic microstrain broadening will further narrow the gap to routine benchtop crystallography.

Beyond benchmark performance, fast and self-auditing powder structure determination opens practical opportunities across chemistry and materials science.
In pharmaceutical development, rapid polymorph, salt and co-crystal screening frequently confronts microcrystalline powders that resist single-crystal growth; seconds-scale generation coupled with margin-based confidence triage allows high-confidence forms to advance directly to final Rietveld refinement while flagging ambiguous cases for targeted 3D ED or solid-state NMR follow-up.
In functional materials discovery and catalysis, fast diffraction inversion lays the groundwork for interpreting \textit{in situ} and \textit{operando} time-resolved powder series---tracking reaction intermediates, framework breathing, guest adsorption and battery phase transitions on experimental timescales---as well as closing the characterization loop inside autonomous self-driving laboratories.
More broadly, PRISM illustrates a general paradigm for inverse problems in the physical sciences: whenever an experimental probe obeys a fast, differentiable forward model---from X-ray and neutron powder diffraction to pair-distribution functions, electron scattering and solid-state spectroscopy---exposing physical residuals both inside a symmetry-preserving generative trajectory and to a verifiable search controller transforms opaque deep learning into transparent, trustworthy scientific discovery.
\clearpage
\section*{Methods}
\label{sec:methods}

\subsection*{Crystallographic symmetry manifold and unified chemical representation}

PRISM represents every crystalline solid directly on the exact symmetry-reduced geometric manifold defined by the International Tables for Crystallography across all seven crystal systems and 230 space groups~\citep{aroyo2016itc,cai2026sala}.
A discrete crystallographic hypothesis $h = (g, Z, \mathcal W)$ specifies the space group $g \in \{1,\dots,230\}$, formula-unit multiplicity $Z$ and Wyckoff orbit assignment $\mathcal W$.
Each independent atomic orbit $o \in \{1,\dots,O\}$ is parametrized by a fixed Wyckoff fractional anchor $a_o \in \mathbb R^3$, an orthonormal tangent basis $C_o \in \mathbb R^{3\times 3}$ over its symmetry-allowed directions and a Cartesian-scale tangent displacement $w_o \in \mathbb R^3$ masked to zero along symmetry-locked axes.
In parallel, the unit cell is parametrized in whitened six-dimensional metric coordinates $z \in \mathbb R^6$ (also denoted $q(t)$ along the flow trajectory in Extended Data Fig.~\ref{fig:extended-data-2}), masked by the crystal-system template (1, 2, 2, 2, 3, 4 or 6 free lattice degrees of freedom from cubic to triclinic) and decoded to a positive-volume lattice matrix $L_{\mathrm{geom}} \in \mathbb R^{3\times 3}$ with volume-prior stabilization at high flow noise.

Deterministic orbit expansion reconstructs all $N$ full-cell heavy-atom fractional coordinates from the asymmetric unit via
\begin{equation}
x_o^{\mathrm{rep}} = a_o + (w_o C_o) L_{\mathrm{geom}}^{-1}, \qquad
f_i = x_{o(i)}^{\mathrm{rep}} R_{g(i)}^{\mathsf T} + t_{g(i)},
\label{eq:prism-expand}
\end{equation}
and full-cell Cartesian velocity fields predicted during generation are pulled back onto the admissible asymmetric-unit tangent space by exact Reynolds group averaging, preserving space-group symmetry identically at every step.

Across material classes, 0D organic molecules, co-crystals, salts and metal complexes enter strictly as two-dimensional molecular graphs; inorganic lattices enter via reduced stoichiometries; and extended 1D--3D polymers and frameworks enter via reticular periodic quotient topologies~\citep{yaghi2003reticular} (or greatest-common-divisor reduced stoichiometric units in the periodic-quotient ablation).
A deterministic hypothesis compiler checks molecular-graph automorphism compatibility ($\phi: H_w \to \mathrm{Aut}(\mathcal G_{\mathrm{mol}})$) for special-position occupancy and enforces mutual exclusion on 0-DOF fixed points to prevent atomic overlap (full mathematical formulation in Supplementary Information).

\subsection*{Unified crystal corpus, deduplication and multi-axis data balancing}

PRISM's neural modules were trained on a unified corpus aggregated from 17 curated experimental and computational repositories---led by CSD~\citep{groom2016csd}, COD~\citep{grazulis2012cod}, MC3D~\citep{talirz2020materialscloud}, CoRE MOF 2019~\citep{chung2019coremof}, CURATED COFs~\citep{ongari2019curatedcof} and HOIP~\citep{kim2017hoip}, alongside 11 specialized materials and polymer collections (full 17-repository breakdown in Supplementary Information).
Repeat determinations and equivalent entries were merged by crystal-family identity-closure deduplication before partitioning into 1,151,473 training, 11,273 validation and 11,574 held-out test crystals (11,548 generator-evaluable) with zero structural leakage.

To counteract pronounced database skew towards monoclinic complexes and common space groups without discarding data, training uses a family-deduplicated, multi-axis temperature-balanced batch sampler ($\alpha = 0.30$) reweighting across six structural axes: chemical category, periodic dimensionality (0D--3D), crystal system, special Wyckoff occupancy, conjugated planar rigidity and conformational flexibility.
All simulated and experimental scans $(2\theta_i, I_i, \lambda)$ map onto a common wavelength-independent momentum-transfer grid $Q = 4\pi\sin\theta/\lambda \in [0.05, 4.60]\,\text{\AA}^{-1}$ (8,192 bins) with inverse-hyperbolic-sine intensity normalization and coverage channels.
During training, crystals are paired with physically simulated multi-view powder profiles spanning four degradation regimes---common experimental conditions, single-artefact extreme tails, joint multi-artefact tails and near-zero-information scans---augmented with online spectral perturbations and 20\% pattern dropout for classifier-free guidance (simulation physics in Supplementary Information).

\subsection*{Deep symmetry predictor and manifold flow-matching generator}

Both deep-learning modules use the same multiscale convolutional--Transformer spectral encoder architecture with Fourier physical-$Q$ positional encodings (8,192 bins to 256 spectral tokens; four Transformer layers in \texttt{P-PXRD}, two in \texttt{G-PXRD}).
The multimodal symmetry predictor (\texttt{P-PXRD}, 57.54M parameters; Extended Data Fig.~\ref{fig:extended-data-1}) fuses a four-layer edge-aware molecular-graph encoder (with graph-automorphism and element-divisibility invariants) and explicit diffraction descriptors---radial Patterson profiles~\citep{patterson1934}, low-$Q$ peak envelopes and centrosymmetry-sensitive Wilson intensity statistics~\citep{wilson1949}---through a six-layer Transformer and gated bidirectional cross-attention refiner.
Mirroring crystallography's deductive hierarchy, macroscopic heads for crystal system (7), Laue class (11), Bravais lattice (14) and centrosymmetry (2) fuse hierarchically to rank all 230 space groups; joint per-atom and cell log-volume regression enforces volume closure for $P(Z\mid\mathrm{SG})$; and Wyckoff heads are masked strictly by International Tables admissibility rules~\citep{aroyo2016itc}.

Conditioned on each compiled hypothesis, the symmetry-manifold generator (\texttt{G-PXRD}, 433.50M parameters; Extended Data Fig.~\ref{fig:extended-data-2}) learns a rectified-flow velocity field~\citep{lipman2023flow,liu2023rectified,cai2026sala} over $(w, z)$ with a 12-layer Orbit-DiT backbone~\citep{peebles2023dit} combining covalent-strain and $3\times3\times3$ periodic contact graphs.
At every ODE step, GPU forward-diffraction kernels compute the candidate's two-shell scattering profile, systematic-absence Bragg comb and directional reciprocal-axis combs ($a^*, b^*, c^*$), injecting live diffraction feedback through global AdaLN pooling, observed-versus-axis-comb alignment on lattice tokens and orbit-level spectral cross-attention.
Predicted full-cell velocities project back onto the Wyckoff tangent space and lattice mask via Reynolds averaging and are integrated over 20 second-order Adams--Bashforth steps with classifier-free guidance (complete architectural dimensions and training hyperparameters in Supplementary Information).

\subsection*{Verifiable closed-loop agent, physical scoring and refinement}

All candidate scoring, diagnostic routing and refinement rely solely on forward diffraction physics and covalent--steric geometry without interatomic potentials.
From the observed scan alone, PRISM estimates smooth amorphous or capillary background via morphological opening and smoothing in linear intensity space to obtain background-subtracted intensity alongside blind quality descriptors (background fraction, noise level, effective $Q$ cutoff and peak width).
Allowing bounded zero-point alignment, each candidate $c$ is scored by a multi-scale physical objective $\mathcal L(c)$ combining broadened $\sqrt{I}$ and linear profile residuals (tolerant to modest lattice offsets and sensitive to weak peaks) with native-resolution linear and $\mathrm{asinh}$ residuals (resolving close conformations), plus covalent restraints gated strictly to 0D molecular solids, periodic clash and volume-consistency penalties, predictor log-prior and an Occam drift regularizer.
While Top-1 ranking follows $\mathcal L(c)$ directly, selective prediction confidence adds the cross-space-group separation margin $\Delta_{\mathrm{SG}} = \mathrm{clip}(\min_{g \neq g^*}\mathcal L(g) - \mathcal L^*, 0, 0.45)$ via $\mathcal L_{\mathrm{eff}} = \mathcal L - \gamma\,\Delta_{\mathrm{SG}}$ ($\gamma=0.35$), prioritizing solutions that uniquely outscore rival symmetries.

PRISM's closed-loop agent orchestrates six physical tools across four isolated operating modes (\texttt{unknown\_sg}, \texttt{known\_sg}, \texttt{fixed\_lattice} and \texttt{true\_symmetry}) while accepting optional expert constraints (such as Sohncke chiral space-group filtering or manual hypothesis seeding).
Starting from broad screening across top-ranked hypotheses (Stage~0), diagnostic regimes route remaining budget across differentiable Pawley Bragg-comb cell and zero-point anchoring~\citep{pawley1981} (Stage~1), annealed flow warm-start resampling with torsional basin hopping~\citep{wales1997basinhopping} when lattices align but intensities mismatch (Stage~2), and algebraic subgroup, supergroup, extinction-variant, alternative-Wyckoff or $Z$-scaling mutations on the 230-space-group graph~\citep{aroyo2016itc} when unexplained low-angle peaks persist (Stage~3).
Top candidates undergo two-stage differentiable Rietveld refinement~\citep{rietveld1969} (Stage~4) under non-degrading Occam gating, automatically bypassing coordinate updates when high background, noise or $Q$-truncation risks overfitting, with calibrated early stopping terminating converged runs (exact weights, policy thresholds and workflow in Supplementary Information).

\subsection*{Baseline methods and comparator protocols}

We benchmarked PRISM against three comparator families under matched capacity and budgets.
For standalone neural ablations (Figs.~\ref{fig:fig2}--\ref{fig:fig4}), we trained a capacity-matched chemistry-only predictor (\texttt{P-noPXRD}, 57.81M parameters, expanding the Pre-LN Transformer to 16 layers without spectral inputs; trained from scratch on the 1,151,473 training split with validation selection) and an unconditioned manifold generator (\texttt{G-noPXRD}, 382.02M parameters, identical Orbit-DiT backbone without diffraction conditioning).
For closed-loop ablations (Fig.~\ref{fig:fig5}), \texttt{One-shot} (single-pass prior-proportional sampling), \texttt{One-shot + Post-Ref} (appending equal-quota Stage~4 refinement) and unpruned \texttt{Fixed-Schedule} share identical frozen weights, hypothesis compiler and physical ranker.

On the 206-pattern real COD benchmark (Figs.~\ref{fig:fig1}D and~\ref{fig:fig6}), PRISM and its neural controls ran on one NVIDIA A800-80GB GPU per target under a 1,800~s wall-clock budget (cap $K=20,480$, checkpoints 30--1,800~s).
Under identical blind chemical inputs and an equal 1,800~s budget over up to eight pre-indexed lattice and space-group hypotheses (median indexing 8.3~s), we evaluated \texttt{FOX-PT}~\citep{favrenicolin2002fox} (CPU parallel tempering, up to $5\times 10^6$ trial moves per run) and \texttt{GALLOP-Pawley}~\citep{spillman2021gallop} (GPU Pawley-guided local optimization).
In Fig.~\ref{fig:fig1}D, curves trace non-dominated checkpoints per method (earliest budget retained for ties; open diamonds mark non-frontier \texttt{GALLOP-Pawley} points), and intermediate PRISM oracle curves reflect retrospective pool availability over each target's archived shortlist plus that checkpoint's Top-1 candidate.

\subsection*{Evaluation benchmarks, experimental conventions and statistical analysis}

Standalone symmetry inference was evaluated on the full held-out test split ($N=11,574$; conditional $Z$ on $n=9,402$ multi-state targets; Fig.~\ref{fig:fig2}A,B).
All synthetic 3D benchmarks use a frozen 1,000-crystal stratified panel (454 0D organic, 252 inorganic, 154 1D polymer and 140 2D/3D framework crystals; 85\% generator-feasible core and 15\% boundary challenge strata), alongside nested panels for five-seed replication ($n=250$), single-factor perturbations ($n=500$), polymorph cross-switching (16 compositionally identical pairs, 32 directed swaps, 10 strictly non-enantiomorphic 0D pairs) and single-A800-GPU timing calibration ($n=100$; Fig.~\ref{fig:fig5}A).
Degradation tests (Fig.~\ref{fig:fig4}) span six composite distortion levels (\texttt{d0}--\texttt{d5}) scaling noise, broadening, zero-point shift and March--Dollase texture~\citep{dollase1986}, three extreme regimes (\texttt{S-t}, \texttt{J-t}, \texttt{Bl.}), zeroed/mismatched counterfactuals and $Q_{\max}$ truncation.
Real validation comprises 206 unseen zero-leakage COD patterns (87 synchrotron, 119 laboratory; 120 0D organic, 28 inorganic, 20 1D polymer, 38 2D/3D framework; signal-to-background ratio on the 124 total-count scans) preserving raw backgrounds, wavelengths and $Q_{\max}$ limits.

Structural accuracy is quantified by whole-$2\times2\times2$-supercell heavy-atom packing RMSD under global proper Kabsch alignment~\citep{kabsch1976,chisholm2005compack}, declaring a target solved strictly below 2~\AA\ (Top-1 on the highest-ranked candidate; pool oracle on the best pool candidate).
In Fig.~\ref{fig:fig3}C, symmetry complexity $|G|$ counts all distinct space-group operations $(R, t)$ modulo unit-cell translations (including identity and centring).
Geometric fidelity tracks relative volume error $|\hat V - V_{\mathrm{r}}|/V_{\mathrm{r}}$, aligned lattice Frobenius error, bond validity and clash-free rate.
Ninety-five per cent confidence intervals use percentile bootstrap resampling with 2,000 resamples across Figs.~\ref{fig:fig2}--\ref{fig:fig5} (family-cluster and target-level on the held-out test split) and DOI-cluster bootstrap resampling across 128 publication clusters (126 DOIs plus two singletons) on the 206 COD scans (Figs.~\ref{fig:fig1}D and~\ref{fig:fig6}A--B); paired solve-rate comparisons use exact two-sided McNemar tests (full specifications in Supplementary Information).
\section*{Data availability}

Crystal structures were compiled from 17 curated repositories, led by the Cambridge Structural Database (CSD)~\citep{groom2016csd}, the Crystallography Open Database (COD)~\citep{grazulis2012cod}, the Materials Cloud three-dimensional structure database (MC3D)~\citep{talirz2020materialscloud}, CoRE MOF 2019~\citep{chung2019coremof}, CURATED COFs~\citep{ongari2019curatedcof} and the hybrid organic--inorganic perovskite dataset~\citep{kim2017hoip} alongside 11 additional public materials and polymer collections (complete breakdown in Supplementary Information).
CSD entries were accessed under an academic licence held by Peking University and cannot be redistributed by the authors; licensed users may retrieve them directly via the Cambridge Crystallographic Data Centre.
All public structures and the 206 unseen experimental powder diffraction scans from COD are openly accessible through COD and the respective public repositories.
Target lists, zero-leakage partition manifests and aggregated evaluation summaries will be archived alongside the source repository upon publication.

\section*{Code availability}

The PRISM source code, trained model checkpoints (\texttt{P-PXRD}, \texttt{P-noPXRD}, \texttt{G-PXRD} and \texttt{G-noPXRD}) and closed-loop evaluation scripts will be made publicly available at \url{https://github.com/WENDI-CAI/PRISM} upon publication.

\section*{Declaration of AI use}

During the preparation of this work, the authors used the Seed model (ByteDance) to assist with data processing, code development for reproducing baseline models used in the benchmarks, results visualization, and language editing and proofreading.
The authors reviewed and edited all outputs and take full responsibility for the scientific content, experimental design, analysis and conclusions.

\section*{Acknowledgements}

This work was supported by the National Natural Science Foundation of China through the Young Scientists Fund--Type A (Grant No. T262500040) and the General Program (Grant No. 22673006).
We gratefully acknowledge Peking University Shenzhen Graduate School and the Shenzhen Government for start-up funding support, and the High-Performance Computing Platform of Peking University and the Seed STEM Fellows Program for providing computational resources and regular discussions.

\section*{Competing interests}

The authors declare no competing interests.
\clearpage
\begingroup
\raggedright
\bibliography{references}
\endgroup

\end{document}